\documentclass[12pt, a4paper]{article}

\usepackage[utf8]{inputenc}
\usepackage[T1]{fontenc}
\usepackage[dvipsnames]{xcolor}
\usepackage{amsmath,amssymb,amsfonts,bm}
\usepackage{mathtools}
\usepackage{physics}
\usepackage{dblfloatfix}
\usepackage{booktabs}
\usepackage{geometry}
\usepackage{caption}
\usepackage{subcaption}
\usepackage{siunitx}
\usepackage{multirow}
\usepackage{authblk}
\usepackage{hyperref}
\usepackage{microtype}
\usepackage{cleveref}
\usepackage{float}
\usepackage{graphicx,placeins}
\newcommand{\D}{\mathcal D}
\newcommand{\GD}{G_{\mathcal D}}

\newcommand{\LD}{\Lambda_{\mathcal D}}
\newcommand{\SigD}{\Sigma_{\mathcal D}}

\makeatletter
\def\@seccntformat#1{\hspace*{0pt}\csname the#1\endcsname.\quad}
\def\section{\@startsection{section}{1}{0pt}
	{3.5ex plus 1ex minus .2ex}
	{2.3ex plus .2ex}
	{\centering\normalfont\large\bfseries}}
\makeatother

\title{\textbf{Constraining the Scale of Gravity in the ADD Model via TRN Black Holes}}

\author[]{Ashfaque Ahmad\thanks{\href{gq0084@myamu.ac.in}{gq0084@myamu.ac.in}}}
\author[]{Sudhir Kumar Gupta\thanks{\href{sudhir.ph@amu.ac.in}{sudhir.ph@amu.ac.in}}}
\author[]{Abbas Ali\thanks{\href{aali.ph@amu.ac.in}{aali.ph@amu.ac.in}}}
\affil[]{Department of Physics, Aligarh Muslim University, Aligarh, UP -- 202002, India}

\date{} 

\hypersetup{pdftitle={Constraining the Scale of Gravity in the ADD Model via TRN Black Holes},
	pdfauthor={Ashfaque Ahmad, Sudhir K. Gupta, Abbas Ali},
	unicode=true,
	colorlinks=true,
	linkcolor=blue,
	citecolor=blue,
	urlcolor=blue
}

\begin{document}
\maketitle

	\begin{abstract}
	We study Tangherlini--Reissner--Nordstr\"om (TRN) black holes in the context of ADD models and constrain the reduced scale of gravity in such models for various values of additional spatial dimensions. We find that the normalized outer (inner) horizon decreases (increases) with the dimensionless charge parmeter $\alpha$ while their separation vanishes at extremality ($\gamma_+ = 1 = \gamma_- $). The allowed range of normalized separation radii shrinks with higher $\mathcal{D}$, dropping from $2$ at $\mathcal{D} = 3$ to about $1.09$ at  $\mathcal{D} = 10$ for $\alpha = 0$. Our investigation reveal that the charge-to-mass ratio, $|Q|/M$ set an lower bound on the reduced gravity scale, $\Lambda_\mathcal{D}$ at extremality. This bound shrinks for larger $|Q|/M$ and higher $\mathcal{D}$, e.g., at $|Q|/M = 10^{-4}$, the bound is about $100$, $3.55$ and $2.21$ TeV for $\mathcal{D} = 3$, $7$ and $10$. These reduce to $10$, $1.65$ and $1.32$ TeV, respectively, as $|Q|/M$ is raised to $10^{-2}$.
	\end{abstract}

\clearpage
\section{Introduction} 
\label{sec:introduction}

Einstein's general theory of relativity provides a successful description of gravity, and black holes are among its most interesting predictions. The possibility of extra spatial dimensions has been explored in models such as, Arkani-Hamed-Dimopoulos-Dvali (ADD)~\cite{Antoniadis:1998ig, Arkani-Hamed:1998jmv} and Randall-Sundrum (RS)~\cite{Randall:1999ee, Randall:1999vf}. These models suggest that the fundamental gravity scale could be low as a few TeV~\cite{Arkani-Hamed:1998jmv, Arkani-Hamed:1998sfv, Cardoso:2005jq, Hoyle:2004cw}, so gravity may become strong enough to form black hole during particle collisions. According to the hoop conjecture~\cite{Thorne:1972ji}, a black hole can form when sufficient energy is concentrated within a sufficiently small region of space. This possibility has led to many studies of microscopic black hole production at the Large Hadron Collider (LHC)~\cite{Argyres:1998qn, Banks:1999gd, Dimopoulos:2001hw, Gingrich:2007fm, Giddings:2001ih, Kanti:2004nr, Cavaglia:2002si,Dimopoulos:2001qe, Koch:2005ks,Yoshino:2006dp}, although no clear signal has been found so far~\cite{CMS:2026cgd, ATLAS:2023vat, ATLAS:2026hzb}. Therefore, it is important to understand carefully how the properties of higher-dimensional black holes depend on the number of spatial dimensions $\D$ and on the reduced gravity scale, $\LD$. 

The Reissner–Nordström (RN)~\cite{Casadio:2015rwa} solution describes a static, electrically charged black hole in $(3+1)$ dimensions. Its higher-dimensional solution is known as the Tangherlini–Reissner–Nordström (TRN) solution~\cite{Tangherlini:1963bw,Emparan:2008eg,Tomizawa:2011mc}. In this solution, the gravitational coupling and the characteristic length scales depend explicitly on $\D$ dimensions, so it allows us to study how extra spatial dimensions affect charged black holes. The TRN geometry has two horizons, an outer event horizon and an inner (cauchy) horizon. Whether these horizons exist depends on the mass, charge, and extra spatial dimensions. When the charge reaches a critical value, the two horizons coincide and the black hole is called extremal. Beyond this value, no real horizons exist. 

Earlier studies, based on Reissner--Nordstr\"om solutions, found that charge reduces the production rate of black holes in collisions~\cite{Casadio:2015rwa, Gingrich:2006qh}. In our previous work~\cite{Ahmad:2026usw}, we studied how the probability of forming a TRN black hole depends on $\alpha$, $\D$, and $\LD$. This motivates us to explore the geometric relationship between the two horizons, the charge-to-mass ratio, and the $\LD$ for $\D$ dimensions. To the best of our knowledge, this relationship has not yet been established in a general form.

In this paper, we study the normalized horizon structure of the TRN black hole. We define inner and outer horizon radii, $\gamma_\pm$ with respect to extremal horizon radius. Using the $\alpha$, we then find the relation between the horizon separation and $\alpha$. This relation gives the charge-to-mass ratio directly from the $\gamma_\pm$, without needing the black-hole mass. We also study how the normalized horizon separation and the charge-to-mass constraints change with the $\D$. In particular, we show how the allowed horizon configurations change with $\D$ and how $\LD$ affects the charge-to-mass ratio. Finally, our analysis gives a geometrical interpretation of the extremality condition through the coincidence of the normalized inner and outer horizons.

The paper is organized as follows. In Sec.~\ref{sec:theory}, we introduce the higher-dimensional TRN geometry, derive the horizon radii, and obtain the relations between the charge parameter and normalized horizon variables. In Sec.~\ref{sec:numerical_analysis}, we study how the normalized horizon separation and the charge-to-mass ratio depend on the $\D$ and $\LD$. Finally, Sec.~\ref{sec:summary} summarizes our results.

\section{Horizon Structure and Extremality of TRN Black Holes}
\label{sec:theory}
To understand the dynamics of the Tangherlini--Reissner--Nordström (TRN) black hole in $(\D+1)$-dimensional spacetime. Which is described by the the Einstein--Maxwell framework, and the action is given as. Throughout this work, we adopt natural units. 
\begin{equation}
		S = \frac{1}{16\pi G_{D+1}}	\int_{\mathcal{M}} d^{D+1}x\,\sqrt{-g} \left(R-F_{\mu\nu}F^{\mu\nu}\right)
\end{equation}
where $G_{D+1}$ is $(D+1)$ dimensional gravitational constant, $R$ is the Ricci scalar, and $F_{\mu\nu}$ represents the Maxwell field-strength tensor. The corresponding TRN black holes solution~\cite{Tangherlini:1963bw, Emparan:2008eg, Tomizawa:2011mc} is described by the following metric,
\begin{equation}
		\begin{gathered}
			ds^2=-f_\D(r)\,dt^2+f_\D(r)^{-1}dr^2+r^2\,d\Omega_{\D-1}^2
			\\ \text{with}~
			f_\D(r)=1-\frac{\SigD}{r^{\D-2}}+\frac{Q^2}{r^{2(\D-2)}},
			\label{eq:metric}
		\end{gathered}
\end{equation}
where, the coefficient $\SigD$ is defined by $\SigD=\frac{2\GD M}{\D-2} \label{eq:sigma}$, $M$ is the ADM mass and $Q$ is the charge. The locations of the horizons are determined by the positive roots of $f_\D(r)=0$. Introducing the variables $x=r^{\D-2}$, this conditions can be written as $x^2-\SigD x+Q^2=0$. For real horizons to exist, the discriminant of this equation must be non-negative, which gives $\SigD^2\ge4Q^2$ and $\D$-dimensional Newton constant given as $\GD={\ell_\D^{\D-2}}/{\LD}$, where $\LD$ is the reduced Planck scale and $\ell_\mathcal{D}$ is the corresponding Planck length. For $\D=3$, this convention reduces to $G_3=\ell_P/m_P$ . The two positive roots of $f_\mathcal{D}(r)=0$ is, 
\begin{equation}
		x_{\pm}	= \frac{\SigD}{2}\left[	1\pm\sqrt{1-\frac{4Q^2}{\SigD^2}}\right].
		\label{eq:roots}
\end{equation}
It is convenient to introduce the dimensionless charge parameter,
\begin{equation}
		\alpha
		= \frac{2|Q|}{\SigD}	
		= (\D-2)\Lambda_{\mathcal{D}}^{\mathcal{D}-1}\frac{|Q|}{ M}.
		\label{eq:alpha}
\end{equation}
The radii of the outer and inner horizons are given by,
\begin{equation}
		\begin{gathered}
			R_{\pm} = \left[\frac{\GD M}{\D-2}\beta_{\pm}(\alpha)\right]^{1/(\D-2)}, \\
			R_{\pm}=\left[\frac{M}{(\D-2)\Lambda_{\mathcal{D}}^{\D-1}}\beta_{\pm}(\alpha)\right]^{1/(\D-2)}.
		\end{gathered}
		\label{eq:horizon_radii}
\end{equation}	
Here, the subscripts $\pm$ denote the outer and inner horizons, respectively, with $\beta_{\pm}(\alpha)=1\pm\sqrt{1-\alpha^2}$. The requirement that $\beta_\pm(\alpha)$ be real imposes the condition $1-\alpha^2\geq 0$, which implies $|\alpha|\leq 1$. Therefore allowed range of $\alpha\in[0,1]$. The discriminant of this equation gives the condition such as,
	
\begin{equation}
		|Q| \leq Q_{\mathrm{ext}}(\D,M)
		=	\frac{\ell_{\mathcal{D}}^{\mathcal{D}-2} M}
		{(\mathcal{D}-2)\Lambda_{\mathcal{D}}}.
		\label{eq:classical_bound}
\end{equation}
Here, $Q_{\mathrm{ext}}$ shows classical extremality bound on the charge. In natural units, $\Lambda_{\mathcal{D}}\ell_\mathcal{D}=1$, we get $Q_{\mathrm{ext}}(\mathcal{D},M)= {M}/{(\mathcal{D}-2)\Lambda_{\mathcal{D}}^{\mathcal{D}-1}}$.
	
For $0\leq\alpha<1$, two distinct horizons, namely the outer-horizon $R_+$ and the inner (Cauchy)-horizon $R_-$, with $R_-<R_+$. In the extremal limit $\alpha=1$, the two horizons coincide, i.e., $R_+=R_-=R_{\mathrm{ext}}$, where the extremal horizon radius is given by $R_{\mathrm{ext}} = \left( {M}/{(\D-2)\LD^{\D-1}} \right)^{{1}/{\D-2}}\label{eq:extremal_radius}$. For $\alpha>1$, the horizon radii become complex, and the singularity is no longer shielded by an event horizon, corresponding to a naked singularity in the classical TRN geometry. This regime is excluded from the present analysis. For simplicity, we further define the dimensionless quantity $\gamma_\pm$ as the ratio of the horizon radii to the extremal horizon radius, $R_{\pm}/R_{\mathrm{ext}} $. Thus $\gamma_\pm$ represents the normalized outer and inner horizon radii.
\begin{equation}
		\gamma_\pm=	R_{\pm}/R_{\mathrm{ext}}=\beta_{\pm}(\alpha)^{1/(\D-2)}.
\end{equation}
	
Substituting the expressions of $\beta_{\pm}(\alpha)$ into Eq.~\eqref{eq:horizon_radii}, we get, 
\begin{equation}
		\gamma_{\pm}(\alpha) = \left[1\pm\sqrt{1-\alpha^{2}}\right]^{\frac{1}{\D-2}}.
		\label{eq:gamma_pm}
\end{equation}
	
Raising both sides of Eq.~\eqref{eq:gamma_pm} to the power $(\mathcal D-2)$ and taking the difference between the outer and inner horizon contributions, we arrive at the following relation,
	\begin{equation}
		\gamma_+^{\mathcal D-2}
		-\gamma_-^{\mathcal D-2}
		=
		2\sqrt{1-\alpha^{2}}.
		\label{eq:gamma_difference}
	\end{equation}
	
This above relation shows how the differences between outer and inner radii depends on the parameter $\alpha$. In the extremal limit, $\alpha = 1$, two horizons coincide, giving $\gamma_+=\gamma_-=1$. Conversely, in the uncharged limit, $\alpha = 0$, the relation reduces to $\gamma_+^{\mathcal D-2}-\gamma_-^{\mathcal D-2}=2$, which corresponds to the Schwarzschild--Tangherlini limit. Thus the parameter $\alpha$ can be directly determined from the normalized horizons radii, without explicitly referring to mass or reduced gravity scale. Furthermore substituting Eq.~\eqref{eq:alpha} into Eq.~\eqref{eq:gamma_difference}, we obtain the charge-to-mass ratio in terms of the normalized horizon radii,
\begin{equation}
	\frac{|Q|}{M} = \frac{A(\gamma_+,\gamma_-)}{(\D-2)\Lambda_{\D}^{\D-1}},
	\label{eq:Q/M}
\end{equation}
with $A(\gamma_+,\gamma_-) = \sqrt{1-\frac{1}{4}\left(\gamma_+^{\D-2}-\gamma_-^{\D-2}\right)^2}$. This shows that the charge-to-mass ratio is directly related to the separation between the outer and inner horizons. For the real and distinct horizons to exist, the expression under the square root must be positive. When it becomes zero, the two horizons coincide, corresponding to the extremal case. Therefore, the requirement of real horizon radii places an upper bound on the charge-to-mass ratio.

\section{Numerical Analysis}
\label{sec:numerical_analysis}

\begin{figure}[htb]
	\centering
	\includegraphics[width=0.45\textwidth]{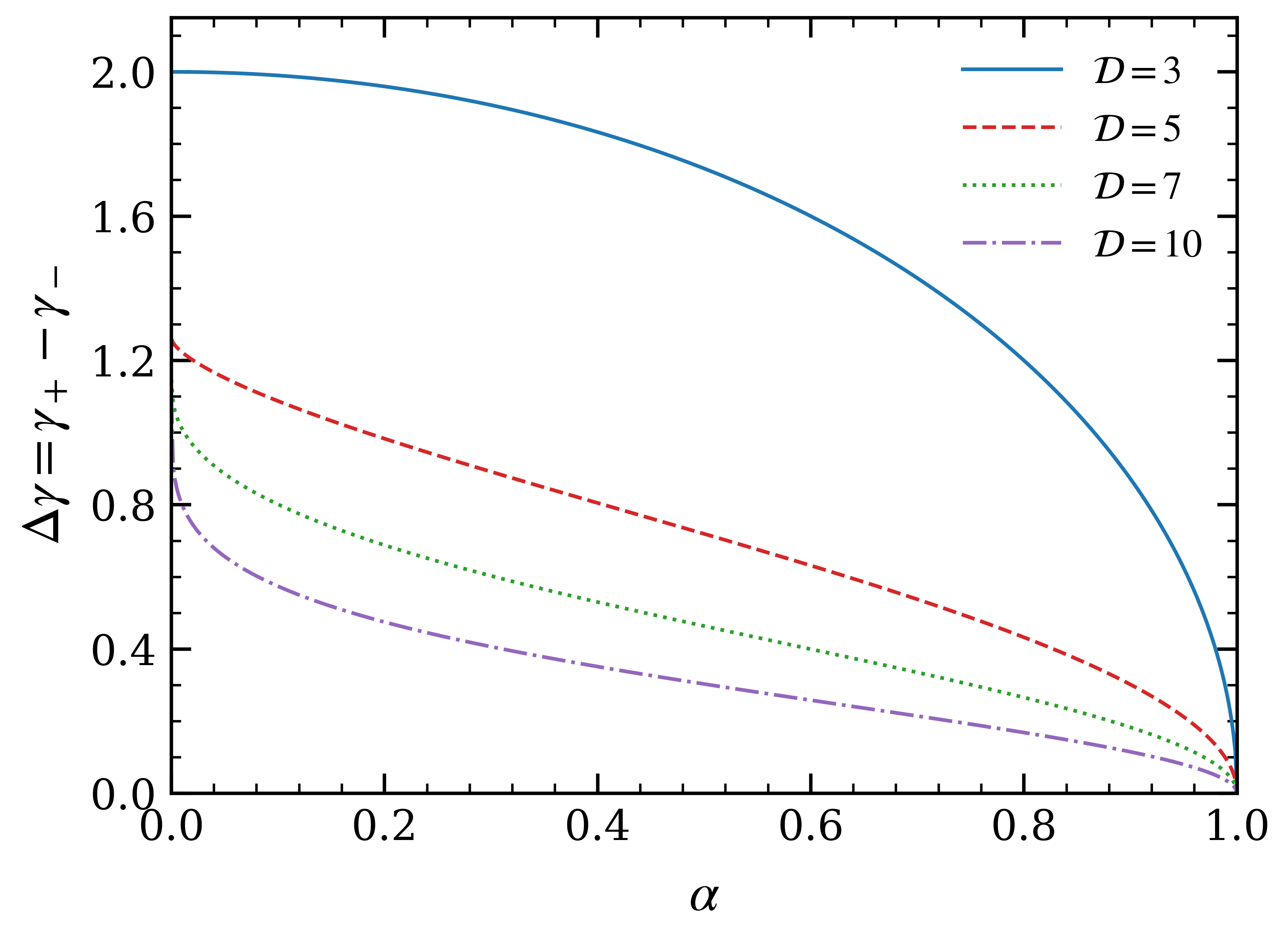}
	\caption{Normalized horizon separation $\Delta\gamma=\gamma_+-\gamma_-$ as a function of $\alpha$ for various values of $\D$.}
	\label{fig:horizon_separation}
\end{figure}

In this section, we study the geometrical and physical properties of TRN black holes using normalised horizon radii. We examine how the horizon geometry and the allowed value of $\LD$ change with $\D$ and $|Q|/M$, through the dimensionless parameter $\alpha$ defined in Eq.~\eqref{eq:alpha}. We first examine how the separation between normalised horizon radii, $\Delta\gamma$ depends on $\alpha$ and $\D$. For $\alpha=0$, the normalized horizon radii become $\gamma_+=2^{\frac{1}{\D-2}}$ and $\gamma_-=0$. Hence, the normalized horizon separation is $\Delta\gamma = 2^{\frac{1}{\D-2}}$.  For $\D=3$, this separation is equal to $2$, where as for $\D=7$, it decreases to approximately $1.15$ and for $\D=10$ it becomes $1.09$ at $\alpha=0$. Thus, higher dimensions have a narrower range of allowed normalised horizon configurations. Further, as $\alpha$ approaches its extremal value the outer horizon decreases while the inner horizon increases and vanishes when the two horizons coincide. The variation of $\Delta\gamma$ with $\alpha$ for different $\D$ is shown in Fig.~\ref{fig:horizon_separation}.

\begin{figure*}[!b]
	\centering
	\includegraphics[width=\textwidth]{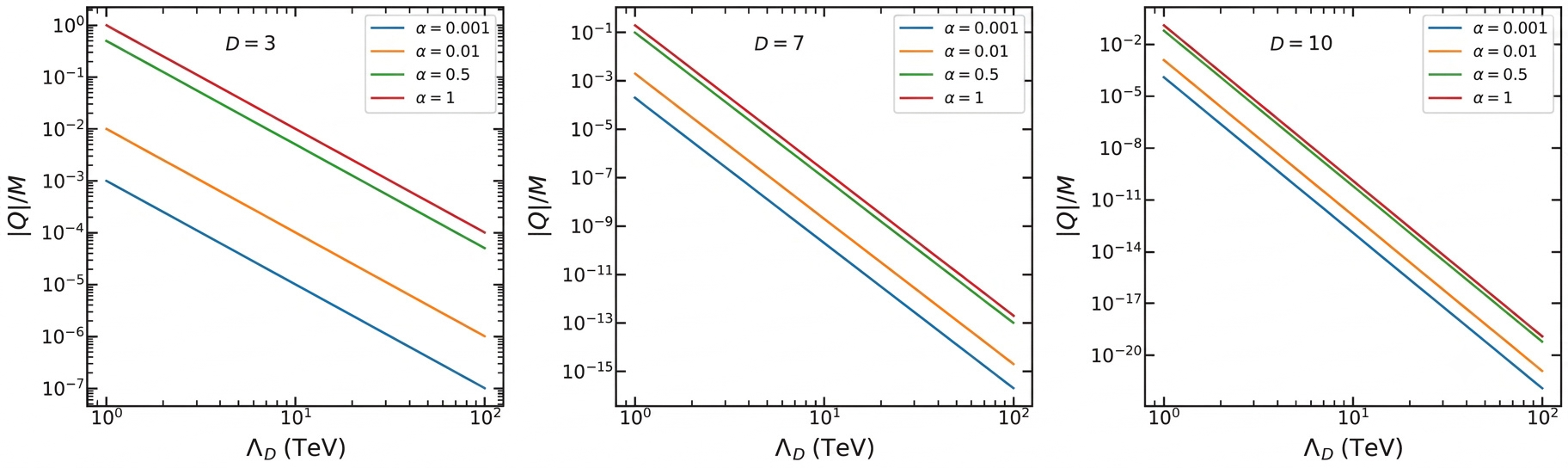}
	\captionof{figure}{The charge-to-mass ratio, ${|Q|}/{M}$ (in TeV units) vs the reduced gravity scale, $\LD$, for $\D=3$ (left), $\D=7$ (middle), and $\D=10$ (right), with different values of $\alpha$.}
	\label{fig:QM_vs_Lambda_alpha1}
\end{figure*}

We now turn to study how the bounds on $\LD$ varies with $|Q|/M$ for different values of $\alpha$ and $\D$, which is shown in Fig~\ref{fig:QM_vs_Lambda_alpha1}. This shows that $|Q|/M$ decreases more rapidly with $\LD$ and more suppressed in higher $\D$. At $\LD=1$~TeV the largest value of $|Q|/M$ is about $1/(\mathcal D-2)$, i.e.\ $1$, $0.2$ and $0.125$ for $\mathcal D=3,7,10$. At $\LD=10$~TeV it drops to about $10^{-2}$, $2\times10^{-7}$ and $10^{-10}$.

\begin{figure*}[h]
	\centering
	\includegraphics[width=\textwidth]{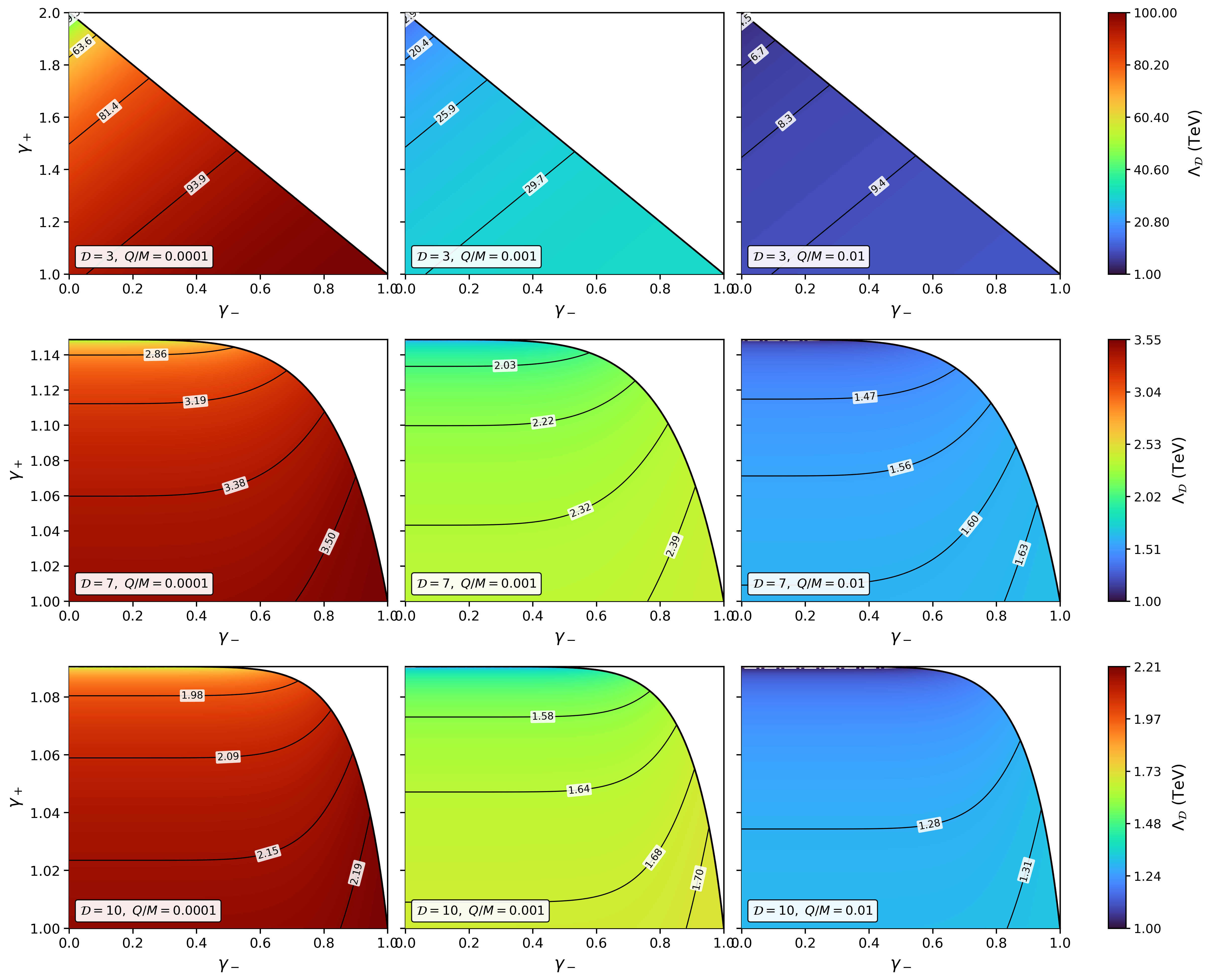}
	\captionof{figure}{Constraint on lower values of reduced gravity scale, $\LD$ in $\gamma_+$--$\gamma_-$ plane, for $\D = 3$  (top), $7$ (middle), and $10$ (bottom) for different values of charge-to-mass ratio, ${|Q|}/{M}$ (in TeV units). The boundary curves represent the extremality of the black hole for the corresponding values of parameter space.}
	\label{fig:Lambda_D_contours}
\end{figure*}

Furthermore, we use the normalised horizon radii to analyse the constraints on the $\LD$ at different values of $|Q|/M$ and $\D$. We can determine the corresponding values of $\LD$ from the normalised horizon configurations (see Eq.~\eqref{eq:Q/M}). Fig.~\ref{fig:Lambda_D_contours} shows how $\LD$ varies over the $(\gamma_-,\gamma_+)$ plane for fixed $|Q|/M$ and $\D$. The allowed horizon configurations lies on a curve in the $(\gamma_-,\gamma_+)$ plane, bounded by $0\leq\gamma_-\leq1$ and $1\leq\gamma_+\leq2^{\frac{1}{\D-2}}$. The solid black line represents the boundary of the allowed region, outside this boundary no physical solution exists. The points inside the boundary are obtained by treating $\gamma_\pm$ as independent variables in Eq.~\eqref{eq:Q/M}. In all subplots, $\LD$ reaches its maximum value at extremal $(\gamma_-,\gamma_+)=(1,1)$ and gets decreases as two horizons move apart. For $\D = 3$, the boundary of the allowed region is a straight line joining $(\gamma_-,\gamma_+)=(0,2)$ and $(1,1)$ and for higher values of $\D$, this boundary becomes curved and allowed the region becomes narrower. Further, for $\D=7$ and $10$ the contours are nearly flat at small $\gamma_-$. This is because $\gamma_-^{\mathcal D-2}$ become very small in this region, so $\LD$ depends mainly on $\gamma_+$. The maximum value of $\gamma_+$ also decreases about $1.15$ for $\D=7$ and $1.09$ for $\D = 10$. The bound on $\LD$ also decreases significantly with higher values of $\D$. For example, $|Q|/M=10^{-4}$ the maximum is $100$~TeV for $\mathcal D = 3$, but only $3.55$~TeV and $2.21$~TeV for $\D = 7$ and $10$. When we increases the value of $|Q|/M$ from $10^{-4}$ to $10^{-2}$, the constraints on $\LD$ shift towards lower values. The bounds on $\LD$ drops from $100$ to $10$~TeV for $\D = 3$, from $3.55$ to $1.65$~TeV for $\D=7$, and from $2.21$ to $1.32$~TeV for $\D = 10$ as shown in Table~\ref{tab:lambda_all_qm}. The change is significant at $\D=3$ but small for higher $\D$. At fixed $|Q|/M$, the constraint on $\LD$ remains nearly unchanged over most of the allowed region and drops sharply only near its edge (for example $\D=10$, $\gamma_+=1.09$, $\gamma_-=0.1$, $|Q|/M=10^{-2}$ gives about $1.01$~TeV, against $1.32$~TeV at extremality).

\begin{table*}[h]
	\centering
	\setlength{\tabcolsep}{6pt}
	\begin{tabular*}{\textwidth}{@{\extracolsep{\fill}}ccccccc}
		\toprule[1.5pt]
		$|Q|/M$ & $\gamma_-$ & $\gamma_+$ & \multicolumn{4}{c}{$\Lambda_{\D}\ (\mathrm{TeV})$} \\
		\cmidrule(lr){4-7}
		& & & $\D = 3$ & $\D = 5$ & $\D = 7$ & $\D = 10$ \\
		\midrule
		& & $1.00$ & $94.50$ & $7.33$ & $3.47$ & $2.17$ \\
		& $0.10$ & $1.06$ & $93.66$ & $7.19$ & $3.38$ & $2.09$ \\
		& & $1.09$ & $93.21$ & $7.10$ & $3.29$ & $1.68$ \\
		\cmidrule(lr){2-7}
		& & $1.00$ & $97.25$ & $7.36$ & $3.47$ & $2.17$ \\
		$10^{-4}$ & $0.35$ & $1.06$ & $96.69$ & $7.23$ & $3.38$ & $2.09$ \\
		& & $1.09$ & $96.39$ & $7.14$ & $3.30$ & $1.68$ \\
		\cmidrule(lr){2-7}
		& & $1.00$ & $98.65$ & $7.42$ & $3.47$ & $2.17$ \\
		& $0.54$ & $1.06$ & $98.27$ & $7.31$ & $3.39$ & $2.09$ \\
		& & $1.09$ & $98.05$ & $7.24$ & $3.32$ & $1.75$ \\
		\cmidrule(lr){2-7}
		& $1.00$ & $1.00$ & $100.00$ & $7.60$ & $3.55$ & $2.21$ \\
		\midrule
		& & $1.00$ & $29.88$ & $4.12$ & $2.36$ & $1.68$ \\
		& $0.10$ & $1.06$ & $29.62$ & $4.05$ & $2.30$ & $1.62$ \\
		& & $1.09$ & $29.48$ & $3.99$ & $2.24$ & $1.30$ \\
		\cmidrule(lr){2-7}
		& & $1.00$ & $30.75$ & $4.14$ & $2.36$ & $1.68$ \\
		$10^{-3}$ & $0.35$ & $1.06$ & $30.58$ & $4.06$ & $2.30$ & $1.62$ \\
		& & $1.09$ & $30.48$ & $4.02$ & $2.25$ & $1.30$ \\
		\cmidrule(lr){2-7}
		& & $1.00$ & $31.20$ & $4.17$ & $2.37$ & $1.68$ \\
		& $0.54$ & $1.06$ & $31.07$ & $4.11$ & $2.31$ & $1.62$ \\
		& & $1.09$ & $31.01$ & $4.07$ & $2.26$ & $1.35$ \\
		\cmidrule(lr){2-7}
		& $1.00$ & $1.00$ & $31.62$ & $4.27$ & $2.42$ & $1.71$ \\
		\midrule
		& & $1.00$ & $9.45$ & $2.32$ & $1.61$ & $1.30$ \\
		& $0.10$ & $1.06$ & $9.37$ & $2.28$ & $1.57$ & $1.25$ \\
		& & $1.09$ & $9.32$ & $2.25$ & $1.53$ & $1.01$ \\
		\cmidrule(lr){2-7}
		& & $1.00$ & $9.72$ & $2.33$ & $1.61$ & $1.30$ \\
		$10^{-2}$ & $0.35$ & $1.06$ & $9.67$ & $2.29$ & $1.57$ & $1.25$ \\
		& & $1.09$ & $9.64$ & $2.26$ & $1.53$ & $1.01$ \\
		\cmidrule(lr){2-7}
		& & $1.00$ & $9.87$ & $2.34$ & $1.61$ & $1.30$ \\
		& $0.54$ & $1.06$ & $9.83$ & $2.31$ & $1.57$ & $1.25$ \\
		& & $1.09$ & $9.81$ & $2.29$ & $1.54$ & $1.05$ \\
		\cmidrule(lr){2-7}
		& $1.00$ & $1.00$ & $10.00$ & $2.40$ & $1.65$ & $1.32$ \\
		\bottomrule[1.5pt]
	\end{tabular*}
	\caption{ Lower bounds on the reduced gravity scale $\LD$ at fixed charge-to-mass ratios $|Q|/M$, across the allowed horizon configurations satisfying $\gamma_+^{\D-2} - \gamma_-^{\D-2} \le 2$.  The results are shown for different horizon parameters $(\gamma_-,\gamma_+)$ and dimensions $\D=3,\,7,$ and $10$.}
		\label{tab:lambda_all_qm}
\end{table*}
\clearpage
\section{Summary}
\label{sec:summary}	

In this work, we studied the horizon structure of Tangherlini--Reissner--Nordstr\"om (TRN) black holes, focusing on the roles of the dimensionless charge parameter, $\alpha$ and the $\LD$. We express the outer and inner horizon radii relative to their extremal limit, as a normalized horizon radii, denoted by $\gamma_\pm$. Our analysis shows that normalized horizons separation shrinks as $\alpha$ increases and finally vanishes at the extremal limit ($\gamma_+ = \gamma_- = 1$). For a fixed $\alpha$, this separation shrinks at higher $\D$, as shown in Fig.~\ref{fig:horizon_separation}. For example, at $\alpha = 0$ ($\gamma_- = 0$), the maximum values of $\gamma_+$ drops from $2$ ($\D = 3$) to about $1.15$ ( $\D = 7$) and further drops to approximately $1.09$ ($\D = 10$). Furthermore, we also study how constraints on $\LD$ varies across the normalized horizon plane for fixed values of the charge-to-mass ratio and $\D$, as shown in Fig.~\ref{fig:Lambda_D_contours}. The allowed horizon configurations are bounded by the curve $\gamma_+^{\D-2}+\gamma_-^{\D-2}=2$.  For $\D = 3$, this boundary is straight line. As $\D$ increases, the curve becomes more curved and more confined as shown in (Fig.~\ref{fig:Lambda_D_contours}). The results show that, for $|Q|/M=10^{-4}$, $10^{-3}$, and $10^{-2}$, the bounds on $\LD$ are $100$, $31.6$, and $10$~TeV for $\D=3$. For $\D=7$, the corresponding bounds are $3.55$, $2.42$, and $1.65$~TeV, while for $\D=10$, they are $2.21$, $1.71$, and $1.32$~TeV, respectively at extremality. These indicate that increasing either the charge-to-mass ratio or the number of extra dimensions leads to stronger constraints on $\LD$, pushing its bound towards lower reduced gravity scales. These results are summarized in Table~\ref{tab:lambda_all_qm} and show the allowed parameter ranges of $|Q|/M$, $\D$, and $\LD$ for existence of TRN black holes.

\end{document}